\documentclass[10pt,conference,letterpaper]{IEEEtran}

\usepackage{cite}
\usepackage{amsmath,amssymb,amsfonts}
\usepackage{algorithmic}
\usepackage{graphicx}
\usepackage{xcolor}
\usepackage{booktabs}
\usepackage{braket}
\usepackage[colorlinks=true, urlcolor=blue, citecolor=black, linkcolor=black]{hyperref}
\hypersetup{pdfauthor={}}
\usepackage{url}
\newcommand{\Jdiag}{J_{\mathrm{diag}}}
\newcommand{\CIdiag}{\mathrm{CI}_{\mathrm{diag}}}
\newcommand{\CItwo}{\mathrm{CI}^{(2)}_{\mathrm{diag}}}

\title{Efficient Trotter Term Ordering for Molecular Hamiltonians Using Perturbative Estimates}
\author{%
\IEEEauthorblockN{Shamminuj Aktar\IEEEauthorrefmark{1},
Alexander J. White\IEEEauthorrefmark{2},
Abhijith Jayakumar\IEEEauthorrefmark{2},
Brendan K. Krueger\IEEEauthorrefmark{1},
Stephan Eidenbenz\IEEEauthorrefmark{1}}
\IEEEauthorblockA{\IEEEauthorrefmark{1}Computing and Artificial Intelligence Division, Los Alamos National Laboratory, Los Alamos, NM 87545, USA}
\IEEEauthorblockA{\IEEEauthorrefmark{2}Theoretical Division, Los Alamos National Laboratory, Los Alamos, NM 87545, USA}
\IEEEauthorblockA{Corresponding author: saktar@lanl.gov}
}

\begin{document}
\maketitle

\begin{abstract}
Trotterization approximates molecular time evolution by applying Hamiltonian-term exponentials in sequence. Because these terms generally do not commute, choosing a better ordering can reduce error at fixed Trotter order and step count. Simulation-driven search can find effective orderings, but evaluating each candidate requires a state-vector simulation whose cost grows exponentially with qubit count.
We replace candidate simulations with perturbative objective scores derived from the leading ordering-dependent correction to the effective Hamiltonian. From the full leading-order state-error estimate $Q$, we develop two approximate scores. The diagonal score $\Jdiag$ uses computational-basis diagonal energies to describe how correction amplitudes accumulate and cancel over time. The configuration-interaction score $\CIdiag$ captures the Hartree--Fock (HF) state's evolution within a small selected space before the correction. Both scores support incremental updates under term moves, allowing simulated annealing (SA) to evaluate candidates without full state-vector evolution.
Across nine diatomic molecules with 4--20 qubits, $\Jdiag$ SA with 100 proposals per nonidentity Pauli term achieves a median per-instance error reduction of about $8\times$ relative to the best coefficient sort at first order, with second-order medians ranging from $1.6\times$ to $16\times$ across sizes at $T=5$. At 20 qubits, first-order $\Jdiag$ SA takes a median of about two minutes per Hamiltonian, roughly $10^6$ times faster than the estimated simulation-driven search cost at the same budget. At $T=100$, $\CItwo$ SA, using HF plus two selected determinants, further reduces the median error by $1.2$--$1.9\times$ relative to $\Jdiag$ SA. These results demonstrate practical molecular term-ordering optimization at lower classical search cost.
\end{abstract}


\section{Introduction}
\label{sec:introduction}

Molecular time evolution is a key component of quantum algorithms for chemical simulation, including energy estimation through quantum phase estimation~\cite{wecker2014gate}. For a molecular Hamiltonian $H$, the evolution operator at time $T$ is $U(T)=e^{-iHT}$. Trotter product formulas approximate this operator by sequentially applying evolutions generated by individual Hamiltonian terms~\cite{trotter1959product,strang1968construction,suzuki1991general}. At fixed evolution time, the accuracy of this approximation depends on the Trotter order, step size, and order in which the terms are applied~\cite{hastings2015improving}.

Because Hamiltonian terms generally do not commute, different orderings can produce different errors at fixed Trotter order and step count. Early work on quantum-chemistry simulation demonstrated that term ordering can reduce approximation error~\cite{hastings2015improving}. Subsequent studies identified molecular dependence in Trotter errors and simulation costs~\cite{babbush2015chemical,poulin2015trotter}, with error bounds sometimes substantially overestimating ground-state energy errors~\cite{babbush2015chemical}. Tranter et al.\ examined molecular ordering strategies, showing bond-length-dependent ordering preferences and comparing coefficient sorting with strategies based on graphs of noncommuting terms and the Trotter error operator~\cite{tranter2019ordering}. These findings motivate optimizing term ordering alongside step size and Trotter order to improve simulation accuracy at a given computational cost.

An effective ordering may allow a target accuracy to be reached with fewer Trotter steps or a lower Trotter order. Finding such an ordering is challenging because a Hamiltonian with $K$ nonidentity Pauli terms admits $K!$ permutations. Simulated annealing (SA)~\cite{kirkpatrick1983optimization} offers a practical way to search this space and has been used to generate reference Trotter orderings~\cite{aktar2026ranking}. We refer to SA using actual state error as its objective as Error-SA. Our results show that Error-SA can reduce error relative to coefficient sorting, but each candidate evaluation requires a Trotter simulation. Full state-vector simulation costs grow exponentially with qubit count, making repeated evaluations expensive for larger active spaces.

Analytical error estimates offer an alternative to evaluating every candidate through simulation. Commutator-based error bounds express product-formula error in terms of nested commutators of Hamiltonian terms~\cite{childs2021trotter}, while cancellation between errors from successive steps can reduce the accumulated error below the sum of per-step error norms~\cite{tran2020interference,layden2022firstorder}. Liu et al.\ developed ordering-aware bounds for geometrically local Hamiltonians and an optimization method for translation-invariant one-dimensional systems~\cite{liu2026ordering}. Perturbative estimates have also been used to optimize product-formula parameters~\cite{mansuroglu2023optimization} and assess molecular Hamiltonian partitionings for eigenvalue estimation~\cite{mehendale2025estimating}. These studies motivate approximate objective scores that capture how Trotter error depends on the initial state and evolution time.

In this work, we propose an efficient SA-based approach to Trotter term ordering for molecular Hamiltonians that replaces the simulations in Error-SA with inexpensive objective scores derived from time-dependent perturbation theory~\cite{dyson1949radiation,sakurai2020modern}. Starting from the leading ordering-dependent correction to the effective Hamiltonian, we derive the leading-order perturbative state response and its associated state-error estimate $Q$. This response describes how the correction acts throughout the evolution from a specified initial state. Contributions generated at different times can reinforce or cancel, so their combined effect is not captured by the correction's norm alone. Although $Q$ provides a reference for evaluating approximate objective scores, computing it with full Hamiltonian dynamics remains expensive during ordering search.

We therefore develop two objective scores based on approximations to this response. The diagonal score $\Jdiag$ approximates the evolution before and after the correction using the diagonal of $H$ in the computational basis. It retains how correction amplitudes accumulate and cancel over time and across contributions reaching the same determinant. The $\CIdiag$ score additionally follows the initial Hartree--Fock (HF) state's evolution within a small configuration-interaction space, while retaining diagonal propagation after the correction. This space can be enlarged by selecting more determinants, allowing a more detailed description of the source-state evolution where the diagonal approximation becomes less reliable, such as at longer times. Both scores support incremental updates under term swaps and reinsertions, allowing SA to evaluate candidate orderings without full state-vector evolution. 

\begin{figure*}[t]
    \centering
    \includegraphics[width=\textwidth]{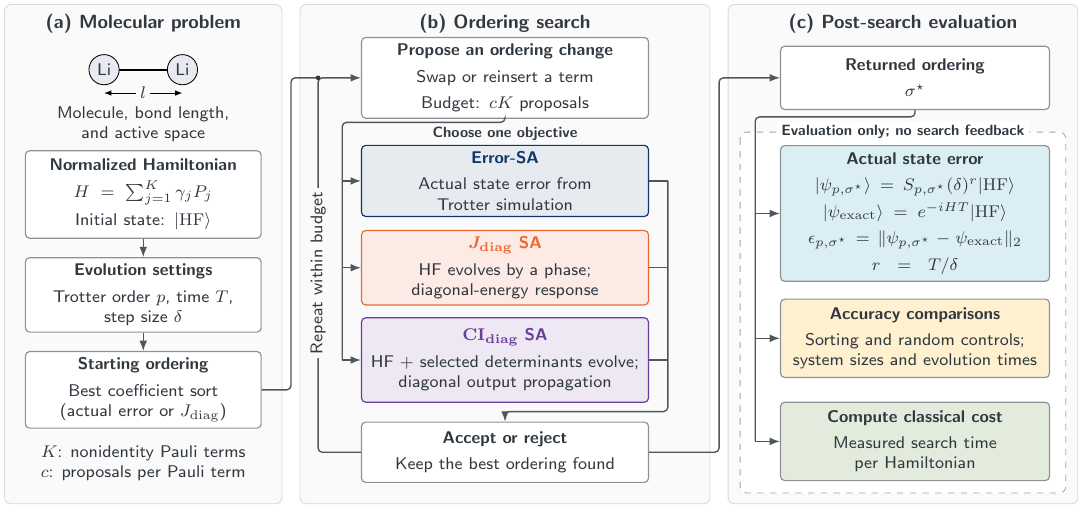}
   \caption{Workflow for finding effective Trotter term orderings using simulated annealing (SA). (a) A molecular Hamiltonian and Trotter configuration define the search problem; $l$ denotes the bond length. (b) Starting from a seed ordering, SA proposes candidates through term swaps and reinsertions. Each candidate is evaluated using actual state error, $\Jdiag$, or $\CIdiag$, and accepted or rejected according to the annealing rule. The search continues for $cK$ proposals, where $K$ is the number of nonidentity Pauli terms, and returns the best ordering found. (c) The returned ordering is evaluated using the actual state error between exact and Trotterized evolutions from the same HF initial state. The recorded search time measures the classical optimization cost.}
    \label{fig:workflow}
\end{figure*}

Our evaluation uses molecular Hamiltonians generated with the Quantum Hamiltonian Analysis Toolkit (QHAT)~\cite{krueger2026qhat,qhatsoftware} and covers nine diatomic molecules with active spaces of 4--20 qubits under first- and second-order Trotter evolution. We compare orderings obtained through coefficient sorting, random sampling, Error-SA, and score-based SA across bond lengths, step sizes, and evolution times. For each Hamiltonian, all accuracy comparisons use the state error from the same HF initial state. We evaluate both the achieved state-error reductions and the classical search cost. Figure~\ref{fig:workflow} summarizes the ordering-search workflow and the evaluation of state errors and classical search costs. This work makes the following contributions.

\begin{itemize}
\item We characterize ordering-dependent Trotter state error across nine diatomic molecules, varying bond length, active-space size, Trotter order, evolution time, and step size.

\item We show that simulation-driven Error-SA substantially reduces state error relative to coefficient sorting through 12 qubits. At $T=5$, $\delta=1$, and $c=100$ proposals per term, median per-instance error reductions relative to the best of four sorting rules are approximately $16\times$ at first order and $19\times$ at second order.

\item We develop two inexpensive objective scores, $\Jdiag$ and $\CIdiag$, from the leading ordering-dependent state response. Incremental updates under term swaps and reinsertions enable SA to evaluate candidates without full state-vector evolution. The adjustable $\CIdiag$ source space accounts for evolution beyond the HF determinant, while $Q$ provides a reference for assessing the approximations.

\item We demonstrate substantial state-error reductions from score-based search. At $T=5$, $\delta=1$, and $c=100$, $\Jdiag$ SA achieves a median per-instance improvement of approximately $8\times$ over the best coefficient sort at first order, with second-order medians ranging from $1.6\times$ to $16\times$ across sizes. At $T=100$ and $\delta=1$, $\CItwo$ SA, using HF plus two selected determinants, further reduces median error by $1.2$--$1.9\times$ relative to $\Jdiag$ SA across 4--20 qubits.

\item We quantify the classical search cost through 20 qubits. At 20 qubits and $c=100$, first-order $\Jdiag$ SA takes a median of about two minutes per Hamiltonian on one CPU core, corresponding to an estimated speedup of roughly $10^6$ over Error-SA at the same proposal budget.
\end{itemize}

\section{Background and Related Work}
\label{sec:background}

\subsection{Molecular Hamiltonians and Time Evolution}
\label{sec:hamiltonian}

We study molecular Hamiltonians in second quantization. After selecting an active space and applying the Jordan--Wigner mapping~\cite{jordan1928wigner}, we write the molecular electronic-structure Hamiltonian as a sum of Pauli strings~\cite{hastings2015improving,babbush2015chemical},
\begin{equation}
    H_{\mathrm{mol}}=sI+\sum_{j=1}^{K}\alpha_jP_j,
    \label{eq:physical_hamiltonian}
\end{equation}
where $P_j$ is a nonidentity $n$-qubit Pauli string and $K$ is the number of nonidentity terms. The coefficients $\alpha_j$ and the constant shift $s$ are real and have units of energy.

We remove the identity term and rescale the remaining Hamiltonian using its coefficient one-norm,
\begin{align}
    \lambda&=\sum_{j=1}^{K}|\alpha_j|,
    \qquad \mathcal N=2\max(E_{\mathrm{ref}},\lambda),\nonumber\\
    H&=\frac{\pi}{\mathcal N}(H_{\mathrm{mol}}-sI)
      =\sum_{j=1}^{K}h_j,\nonumber\\
    h_j&=\gamma_jP_j,
    \qquad \gamma_j=\frac{\pi\alpha_j}{\mathcal N},
    \label{eq:normalization}
\end{align}
with $E_{\mathrm{ref}}=1$ Hartree. The normalized generator $H$ is dimensionless and satisfies $\|H\|_2\leq\pi/2$, where $\|\cdot\|_2$ denotes the operator spectral norm. Removing $sI$ removes a common global phase from the exact and Trotterized evolutions, leaving their state-vector distance unchanged. The normalization can vary with geometry and active space but is fixed across all ordering comparisons for a given Hamiltonian.

All evolutions start from the Hartree--Fock (HF) determinant. The exact state at dimensionless evolution time $T$ is
\begin{equation}
    \ket{\psi_{\mathrm{exact}}(T)}
    =e^{-iHT}\ket{\mathrm{HF}}.
    \label{eq:exact_evolution}
\end{equation}
For each Hamiltonian, we use the same initial state for every Trotter ordering and the exact reference. The molecular systems and evolution settings are specified in Section~\ref{sec:setup}.

\subsection{Product Formulas and Ordering-Dependent State Error}
\label{sec:trotter}

Let $\sigma$ specify the order in which the $K$ Hamiltonian terms are applied, and write
\[
    A_j=h_{\sigma(j)},
    \qquad R_j(\tau)=e^{-i\tau A_j}.
\]
A first-order Trotter step applies $A_1$ first and $A_K$ last. Since operators act on states from right to left, the step operator is~\cite{trotter1959product}
\begin{equation}
    S_{1,\sigma}(\delta)
    =R_K(\delta)\cdots R_2(\delta)R_1(\delta).
    \label{eq:S1}
\end{equation}
The symmetric second-order step applies a forward half-sweep followed by its reverse~\cite{strang1968construction,suzuki1991general},
\begin{equation}
\begin{split}
    S_{2,\sigma}(\delta)
    ={}&R_1(\delta/2)\cdots R_{K-1}(\delta/2)R_K(\delta)\\
    &\times R_{K-1}(\delta/2)\cdots R_1(\delta/2),
\end{split}
    \label{eq:S2}
\end{equation}
where the two central half-step evolutions under $A_K$ have been combined.

We reuse the same permutation at every step. With $n_{\mathrm{steps}}$ steps per unit of evolution, the step size is $\delta=1/n_{\mathrm{steps}}$. For a total evolution time $T$, we require an integer number of steps $r=T/\delta$ and compute
\begin{align}
    \ket{\psi_{p,\sigma}(T)}
    &=S_{p,\sigma}(\delta)^r\ket{\mathrm{HF}},\nonumber\\
    \epsilon_{p,\sigma}(T,\delta)
    &=\left\|
        \ket{\psi_{p,\sigma}(T)}
        -\ket{\psi_{\mathrm{exact}}(T)}
      \right\|_2,
    \label{eq:state_error}
\end{align}
where $p\in\{1,2\}$ is the Trotter order and the norm is the Euclidean norm of the state-vector difference. We do not align the global phases before computing this distance, so the error includes any relative global phase between the two states.

Changing the order of noncommuting terms can change the approximate evolution and the state error $\epsilon_{p,\sigma}$ at fixed evolution time, Trotter order, and step count~\cite{tranter2019ordering,liu2026ordering}. We compare orderings generated by four coefficient-sorting rules, fixed random permutations, and SA, as described in Section~\ref{sec:setup}.

\subsection{Related Work}
\label{sec:related}

\paragraph{Molecular term ordering and circuit optimization}
Tranter et al.\ studied coefficient sorting, incompatibility-graph strategies, and error-operator objectives for molecular Hamiltonians~\cite{tranter2019ordering}. Our scores instead depend on the initial state and evolution time. Tate et al.\ evaluated graph-coloring-based orderings on 1D and 2D Heisenberg-style Hamiltonians~\cite{tate2026commutation}. Tomesh et al.\ combined commuting-term grouping with traveling-salesperson optimization to improve accuracy and reduce gate counts~\cite{tomesh2021ordering}. Microsoft's QDK for chemistry also provides term-ordering and grouping tools for Hamiltonian simulation~\cite{Microsoft_Quantum_Development_Kit}. Reordering within a commuting group preserves its unitary and can enable gate cancellations, whereas reordering noncommuting groups can change Trotter error. Our focus is on reducing state error at fixed Trotter order and step count.

\paragraph{Error estimates as optimization objectives}
Commutator-scaling bounds use the noncommuting structure of the Hamiltonian to bound product-formula error~\cite{childs2021trotter}. Liu et al.\ developed ordering-aware bounds for geometrically local Hamiltonians and an ordering optimizer for translation-invariant one-dimensional systems~\cite{liu2026ordering}. These operator-norm bounds hold uniformly over initial states. State-dependent analyses instead bound the error for a specified input state~\cite{burgarth2023statedependent,burgarth2024strong}, while studies of interference show how cancellation can reduce accumulated error~\cite{tran2020interference,layden2022firstorder}. Our objective scores approximate the accumulated state error from the HF state.

Perturbative estimates have also been used to optimize simulation schemes and predict their errors. Mansuroglu et al.\ optimized product-formula parameters using perturbative error expressions~\cite{mansuroglu2023optimization}. Mehendale et al.\ used perturbative eigenvalue-error estimates to compare molecular Hamiltonian partitionings~\cite{mehendale2025estimating}. Tran et al.\ combined Magnus expansions and Pauli propagation to choose Trotterization sequences and variationally optimize simulation circuits using error-generator objectives~\cite{tran2026variationalerrorgeneratoroptimizationquantum}. Morgan et al.\ used leading-order perturbation theory and spectral analysis to explain oscillatory molecular Trotter state errors and predict their long-time behavior~\cite{morgan2026prediction}. Here, we keep the Hamiltonian decomposition and term evolution times fixed, optimizing a single permutation reused at every step. The leading-order state-error estimate $Q$ provides a reference for assessing our approximate objective scores.
%, whose incremental updates make repeated candidate evaluations practical.

\paragraph{Randomized and learned ordering strategies}
Randomized simulation methods sample term orderings or individual Hamiltonian terms to improve simulation guarantees~\cite{childs2019randomization,campbell2019random}. Our fixed-random controls instead sample a permutation once and reuse it at every Trotter step. For Heisenberg Hamiltonians, transformer models have been used to select among structured ordering candidates~\cite{aktar2026structure} and to predict orderings from SA reference data~\cite{aktar2026ranking}. Our searches optimize each molecular Hamiltonian directly without a training dataset. We evaluate the resulting orderings using actual state error and measure the classical cost of finding them.

\section{Perturbative Scores for Term Ordering}
\label{sec:scores}

\subsection{Ordering-Dependent Corrections and the Full Response}
\label{sec:response}

For sufficiently small $\delta$, a Trotter step can be written as
$S_{p,\sigma}(\delta)=e^{-i\delta H_{\mathrm{eff},p,\sigma}}$,
with the logarithm chosen continuously from $\delta=0$. For Eqs.~\eqref{eq:S1}--\eqref{eq:S2}, the effective Hamiltonians are~\cite{babbush2015chemical,childs2021trotter}
\begin{align}
    H_{\mathrm{eff},1,\sigma}
    &=H+\delta D_{1,\sigma}+O(\delta^2),\nonumber\\
    H_{\mathrm{eff},2,\sigma}
    &=H+\delta^2D_{2,\sigma}+O(\delta^4).
    \label{eq:effective_hamiltonian}
\end{align}
The first-order correction is
\begin{equation}
    D_{1,\sigma}
    =\frac{i}{2}\sum_{r<s}[A_r,A_s].
    \label{eq:D1}
\end{equation}
The sign of Eq.~\eqref{eq:D1} follows from our convention that $A_1$ acts first. Reversing the sequence changes the sign of $D_{1,\sigma}$. Commuting pairs contribute nothing, and reversing an anticommuting pair changes the sign of its contribution, affecting how pair contributions reinforce or cancel.

For the symmetric second-order step, let $B_r=\sum_{s>r}A_s$. The leading correction is
\begin{equation}
    D_{2,\sigma}
    =\sum_{r=1}^{K-1}
    \left(
        \frac{[A_r,[A_r,B_r]]}{24}
        -\frac{[B_r,[B_r,A_r]]}{12}
    \right).
    \label{eq:D2}
\end{equation}
Both corrections are Hermitian. Symmetry removes odd powers of $\delta$ from the second-order effective Hamiltonian, leaving a leading quadratic correction.

At fixed $T$, first-order time-dependent perturbation theory in $\delta^pD_{p,\sigma}$ gives~\cite{dyson1949radiation,sakurai2020modern}
\[
    \ket{\psi_{p,\sigma}(T)}
    -\ket{\psi_{\mathrm{exact}}(T)}
    \simeq-i\delta^p\ket{q_{p,\sigma}(T)},
\]
\begin{equation}
    \ket{q_{p,\sigma}(T)}
    =\int_0^T e^{-iH(T-t)}D_{p,\sigma}
      e^{-iHt}\ket{\mathrm{HF}}\,dt.
    \label{eq:full_response}
\end{equation}
The corresponding state-error estimate is
\begin{equation}
    Q_{p,\sigma}(T,\delta)
    =\delta^p\|q_{p,\sigma}(T)\|_2
    \simeq\epsilon_{p,\sigma}(T,\delta).
    \label{eq:Qscore}
\end{equation}
For either Trotter order, this retains only the first-order response to $D_{p,\sigma}$. Higher-order effective-Hamiltonian and response terms are omitted, so $Q$ is not a rigorous bound and may lose accuracy at long times. The integral includes evolution before and after the correction acts. Its full-space evaluation remains expensive, so we use $Q$ as a reference for the approximate scores rather than as a search objective.

Let $H\ket{\varphi_j}=E_j\ket{\varphi_j}$, with orthonormal eigenstates, and define
$\beta_j=\braket{\varphi_j|\mathrm{HF}}$ and
$V_{mj}=\bra{\varphi_m}D_{p,\sigma}\ket{\varphi_j}$.
Here $j$ and $m$ label components before and after the correction. Expanding HF in this basis gives
\begin{align}
    e^{-iH(T-t)}&D_{p,\sigma}e^{-iHt}\ket{\mathrm{HF}}\nonumber\\
    &=\sum_m e^{-iE_mT}\sum_jV_{mj}\beta_j
      e^{i\omega_{mj}t}\ket{\varphi_m},
    \label{eq:integrand_eigen}
\end{align}
where $\omega_{mj}=E_m-E_j$. The phases combine as
$e^{-iE_m(T-t)}e^{-iE_jt}=e^{-iE_mT}e^{i\omega_{mj}t}$.
Integrating the time-dependent factor gives
\begin{equation}
    g_T(\omega)
    =\int_0^T e^{i\omega t}\,dt
    =\begin{cases}
        (e^{i\omega T}-1)/(i\omega),&\omega\neq0,\\
        T,&\omega=0.
    \end{cases}
    \label{eq:time_kernel}
\end{equation}
The response and its norm are therefore
\begin{align}
    a_m&=\sum_jV_{mj}\beta_jg_T(\omega_{mj}),\nonumber\\
    \ket{q_{p,\sigma}(T)}
    &=\sum_m e^{-iE_mT}a_m\ket{\varphi_m},\nonumber\\
    Q_{p,\sigma}(T,\delta)
    &=\delta^p\left(\sum_m|a_m|^2\right)^{1/2}.
    \label{eq:Q_eigenbasis}
\end{align}
Orthonormality removes the unit-magnitude output phases from the norm. When $|\omega_{mj}|T\ll1$, contributions at different times are nearly in phase and $|g_T|\approx T$. For $|\omega_{mj}|T\gg1$, oscillations limit accumulation, with $|g_T|\leq2/|\omega_{mj}|$. Summing over $j$ before taking $|a_m|^2$ retains interference between source components reaching the same output eigenstate.

\subsection{The Diagonal Score \texorpdfstring{$\Jdiag$}{J-diag}}
\label{sec:Jscore}

\paragraph{Diagonal score}
The $\Jdiag$ score replaces both propagators in Eq.~\eqref{eq:full_response} with evolution under $H_d=\operatorname{diag}(H)$ in the computational basis. Its eigenstates are the determinants $\ket z$, with diagonal energies $E_z^d=\bra{z}H\ket z$. Define
\begin{equation}
    d_{p,\sigma,z}
    =\bra{z}D_{p,\sigma}\ket{\mathrm{HF}}.
    \label{eq:diagonal_data}
\end{equation}
Under $H_d$, HF acquires only a phase before the correction, as does each output determinant afterward. The response amplitude at $z$ is
$e^{-iE_z^dT}d_{p,\sigma,z}g_T(E_z^d-E_{\mathrm{HF}}^d)$,
giving the squared estimate
\begin{align}
    J_{p,\sigma}(T,\delta)
    &=\delta^{2p}\sum_z
      |d_{p,\sigma,z}|^2
      W_T(E_z^d-E_{\mathrm{HF}}^d),\nonumber\\
    W_T(\omega)
    &=|g_T(\omega)|^2
    =\begin{cases}
        4\sin^2(\omega T/2)/\omega^2,&\omega\neq0,\\
        T^2,&\omega=0.
    \end{cases}
    \label{eq:Jscore}
\end{align}
We call $\sqrt{J_{p,\sigma}}$ the $\Jdiag$ score. It approximates $Q_{p,\sigma}$ using diagonal-energy differences rather than exact excitation energies. As $T\to0$ at fixed Hamiltonian and ordering, $W_T(\omega)\simeq T^2$, giving
$\sqrt{J_{p,\sigma}}\simeq\delta^pT\|D_{p,\sigma}\ket{\mathrm{HF}}\|_2$.
At longer times, its accuracy depends on two neglected effects: the evolution of HF into other determinants before the correction and the mixing of output determinants afterward.

\paragraph{Score computation}
Only determinants reached by $D_{p,\sigma}\ket{\mathrm{HF}}$ need to be stored. Pauli-product contributions reaching the same determinant are summed in $d_{p,\sigma,z}$ before squaring, preserving their interference. The HF component is included because the state-error metric is sensitive to the global-phase difference between the two states.

\subsection{\texorpdfstring{$\CIdiag$}{CI-diag}: Including Source-State Evolution}
\label{sec:CIdiag}

$\CIdiag$ allows HF to evolve within a small configuration-interaction (CI) space before the correction, while retaining diagonal propagation afterward. We write $\mathrm{CI}^{(k)}_{\mathrm{diag}}$ when up to $k$ additional determinants are selected. Denoting the number actually selected by $m_k\le k$, the space is
\begin{equation}
    \mathcal P_k
    =\operatorname{span}
    \{\ket{\mathrm{HF}},\ket{z_1},\ldots,\ket{z_{m_k}}\}.
    \label{eq:CIspace}
\end{equation}

\paragraph{Determinant selection}
Motivated by perturbative selection in selected CI~\cite{huron1973cipsi}, we rank determinants coupled directly to HF. Applying the off-diagonal Pauli terms of $H$ to $\ket{\mathrm{HF}}$ generates candidate determinants $\ket u\ne\ket{\mathrm{HF}}$. We sum contributions to each candidate to obtain its coupling $\bra{u}H\ket{\mathrm{HF}}$. Candidates with coupling magnitude at most $10^{-14}$ are discarded. The remaining candidates are ranked by
\begin{equation}
\begin{split}
    \mathcal I_u&=\frac{|\bra{u}H\ket{\mathrm{HF}}|\,|\omega_u|}
                  {\omega_u^2+\eta^2},\\
    \omega_u&=E_u^d-E_{\mathrm{HF}}^d,\qquad\eta=10^{-3},
\end{split}
    \label{eq:CIselection}
\end{equation}
in units of the normalized generator. We select the $k$ highest-ranked candidates, breaking ties by increasing determinant index. If fewer than $k$ candidates remain, all are used. For $|\omega_u|\gg\eta$, $\mathcal I_u$ approaches the first-order coefficient magnitude
$|\bra{u}H\ket{\mathrm{HF}}|/|\omega_u|$. The space is built once per Hamiltonian and fixed during ordering search.

\paragraph{Source evolution}
Let $\mathsf P_k$ project onto $\mathcal P_k$. Diagonalizing $H_P=\mathsf P_kH\mathsf P_k$ within this $(m_k+1)$-dimensional space gives $H_P\ket{\chi_\mu}=E^P_\mu\ket{\chi_\mu}$. With $b_\mu=\braket{\chi_\mu|\mathrm{HF}}$, the source evolves as
\begin{equation}
    e^{-iH_Pt}\ket{\mathrm{HF}}
    =\sum_{\mu=0}^{m_k}b_\mu e^{-iE^P_\mu t}\ket{\chi_\mu}.
    \label{eq:CI_source}
\end{equation}
All $m_k+1$ components are retained. HF remains the initial state and evolves within $\mathcal P_k$; it is not replaced by a CI ground state.

\paragraph{CI-diagonal score}
Using diagonal propagation after the correction gives
\begin{equation}
    \ket{q^{\mathrm{CI}(k)}(T)}
    =\int_0^T e^{-iH_d(T-t)}D_{p,\sigma}
      e^{-iH_Pt}\ket{\mathrm{HF}}\,dt.
    \label{eq:CI_response}
\end{equation}
Expanding in source eigenstates $\ket{\chi_\mu}$ and output determinants $\ket z$, and defining
$v_{p,\sigma,z\mu}=\bra{z}D_{p,\sigma}\ket{\chi_\mu}$,
gives the squared estimate
\begin{equation}
    \mathrm{CI}^{(k)}_{p,\sigma}(T,\delta)
    =\delta^{2p}\sum_z\left|
      \sum_{\mu=0}^{m_k}b_\mu v_{p,\sigma,z\mu}
      g_T(E_z^d-E^P_\mu)
      \right|^2.
    \label{eq:CIscore}
\end{equation}
We call $\sqrt{\mathrm{CI}^{(k)}_{p,\sigma}}$ the $\mathrm{CI}^{(k)}_{\mathrm{diag}}$ score. The output phase $e^{-iE_z^dT}$ drops out of the norm. Setting $k=0$ recovers $\mathrm{CI}^{(0)}_{p,\sigma}=J_{p,\sigma}$.

\paragraph{Score computation}
Source contributions are summed before squaring, preserving their interference at each output determinant. The outer sum includes all determinants reached by $D_{p,\sigma}$ from $\mathcal P_k$, including those outside it. No Hamiltonian on the outputs is diagonalized. All CI-based searches reported here use $\CItwo$, with HF plus up to two selected determinants.

\begin{figure*}[t!]
    \centering
    \includegraphics[width=\textwidth]{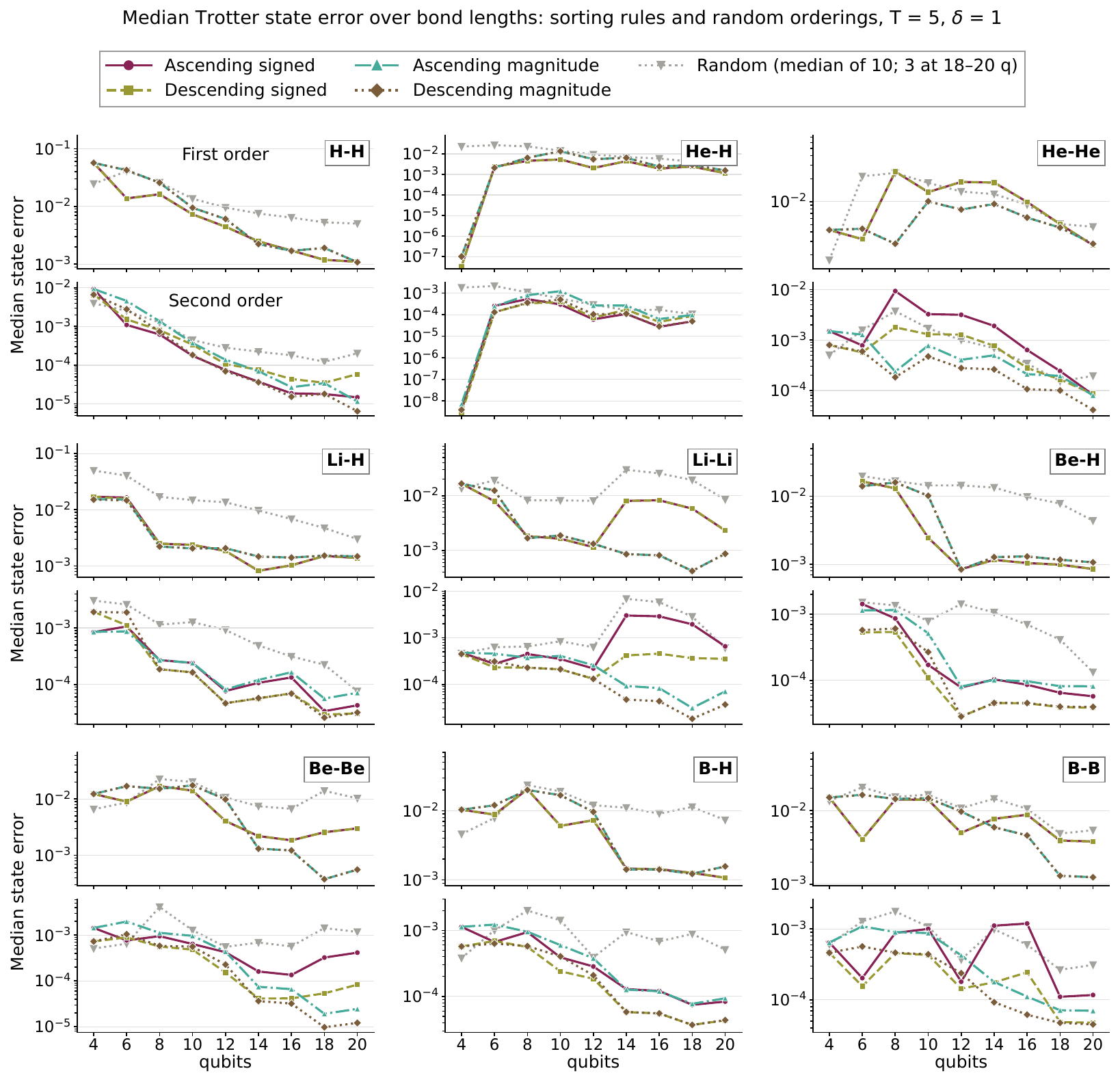}
    % Confirm three random permutations at 20 qubits and update
    % the internal figure legend to match the caption.
    \caption{Median Trotter state error versus qubit count for four coefficient-based sorting rules and random orderings across nine molecules at $T=5$ and $\delta=1$. Each molecular panel shows first-order results above second-order results. Colors and markers distinguish ascending and descending sorting by signed coefficient and coefficient magnitude. The light gray dotted curve shows the random-ordering reference, using ten permutations per Hamiltonian (three at 18 and 20 qubits). Coefficient sorting often gives lower median errors than random ordering, but the best sorting rule varies with the molecule, active-space size, and Trotter order. Vertical axes are logarithmic, with panel-specific limits. All evolutions start from the HF state.}
    \label{fig:sorts_random}
\end{figure*}

\subsection{Simulated Annealing and Incremental Score Updates}
\label{sec:SA}

We use simulated annealing (SA)~\cite{kirkpatrick1983optimization} to search for term orderings, following the workflow in Fig.~\ref{fig:workflow}. We compare three objectives $f(\sigma)$:
\begin{itemize}
\item Error-SA: the actual state error $\epsilon_{p,\sigma}$ in Eq.~\eqref{eq:state_error}. Each candidate requires a Trotter evolution, while the exact reference state is computed once per Hamiltonian and target time.
\item $\Jdiag$ SA: $\sqrt{J_{p,\sigma}}$ from Eq.~\eqref{eq:Jscore}.
\item $\CItwo$ SA: $\sqrt{\mathrm{CI}^{(2)}_{p,\sigma}}$ from Eq.~\eqref{eq:CIscore}.
\end{itemize}
For the score-based searches, actual state error is evaluated after optimization to assess the returned ordering.

Error-SA starts from the coefficient sort with the smallest actual state error. Both score-based searches start from the sort with the smallest $\Jdiag$ score, so seed selection requires no state-vector evolution. From this initial ordering $\sigma_0$, SA proposes term swaps and reinsertions. For $f(\sigma_0)>0$ and temperature $\theta>0$, a candidate $\sigma'$ with $\Delta f=f(\sigma')-f(\sigma)$ is accepted with probability
\begin{equation}
    P_{\mathrm{accept}}
    =\min\{1,\exp[-\Delta f/(\theta f(\sigma_0))]\}.
    \label{eq:SA_acceptance}
\end{equation}
Moves that leave the objective unchanged or reduce it are always accepted. Normalizing by $f(\sigma_0)$ makes acceptance independent of a common positive rescaling of the objective, including the factor $\delta^p$ in the perturbative scores. The temperature decreases geometrically over $cK$ proposals, where $c$ is the budget per nonidentity Pauli term, and the best visited ordering is returned. All searches use this acceptance rule, with proposal distributions specified in Section~\ref{sec:setup}.

\begin{figure*}[t!]
    \centering
    \includegraphics[width=0.99\textwidth]{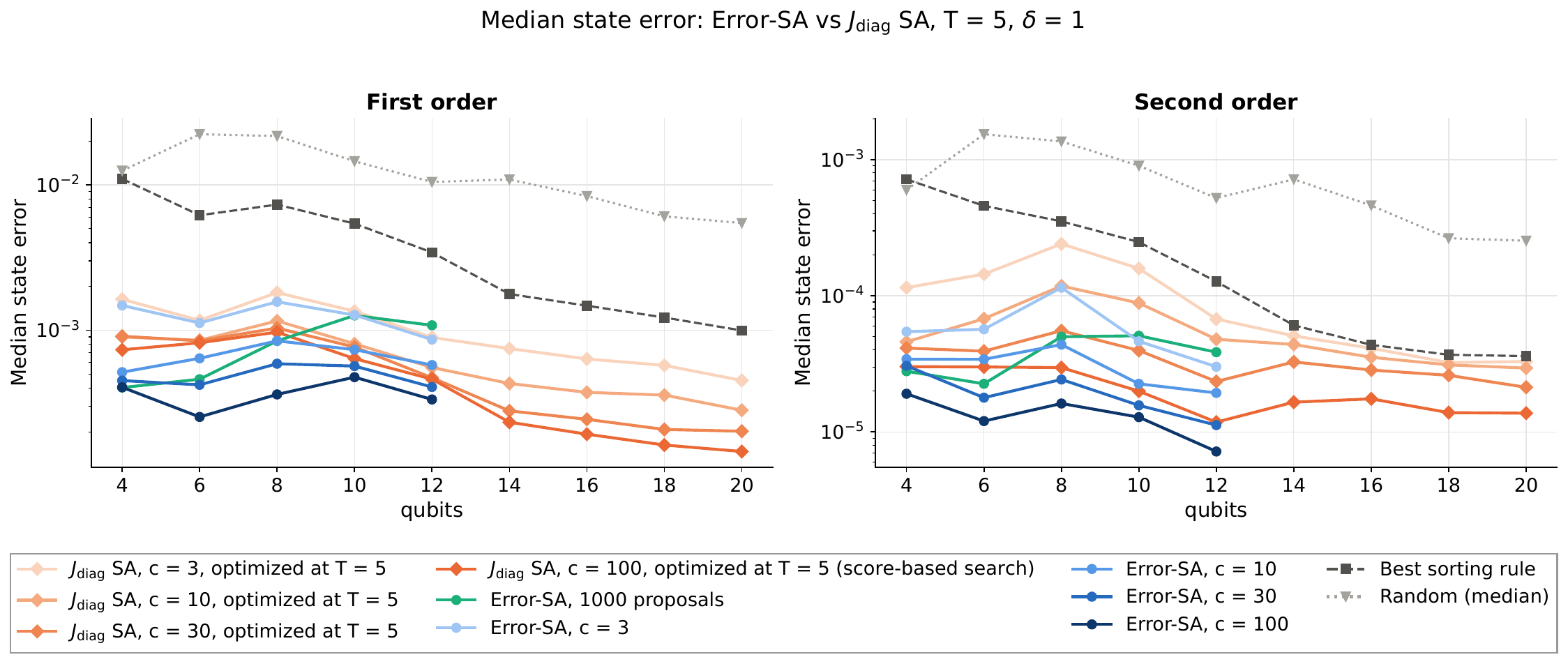}
    \caption{Median actual Trotter state error after $\Jdiag$ SA and Error-SA at $T=5$ and $\delta=1$, for first-order (left) and second-order (right) evolution. Budgets are $c\in\{3,10,30,100\}$ proposals per nonidentity Pauli term; the green curve shows Error-SA with 1000 total proposals. Gray curves show the per-instance best sorting rule and the random-ordering reference. At each qubit count, the curves use the same Hamiltonians: 90 at 6, 8, 14, and 16 qubits, 78 (74) at 4, 83 at 10, 48 at 12, and 27 at 18 and 20 qubits for first (second) order, except 24 at 20 qubits for second order. Error-SA curves end at 12 qubits. $\Jdiag$ SA uses the perturbative score during search and the plotted errors are evaluated afterward. $\Jdiag$ SA finds lower-error orderings than the best coefficient sort even in larger active spaces, at substantially lower search cost than Error-SA (Fig.~\ref{fig:search_cost_J}).}
    \label{fig:J_SA_error}
\end{figure*}

The score-based searches evaluate moves by updating stored amplitudes. Reinserting a term across $\ell$ others reverses $\ell$ pairs; swapping positions $i<j$ reverses the swapped pair and the pairs formed by each swapped term with the intervening terms. At first order, only reversed noncommuting pairs change the correction in Eq.~\eqref{eq:D1}. Second-order moves require updates to the affected nested commutators in Eq.~\eqref{eq:D2}.

For $\Jdiag$, let $d$ contain the amplitudes in Eq.~\eqref{eq:diagonal_data} and let $W$ be the diagonal matrix of time weights. Updating $d$ by $\Delta d$ changes the squared score by
\begin{equation}
    \Delta J
    =\delta^{2p}\left[
        2\operatorname{Re}(d^\dagger W\Delta d)
        +\Delta d^\dagger W\Delta d
      \right].
    \label{eq:incremental_J}
\end{equation}
Similarly, for $\CIdiag$, define
$c_z=\sum_{\mu=0}^{m_k}b_\mu v_{z\mu}g_T(E_z^d-E^P_\mu)$,
suppressing $p,\sigma$. The squared-score change is
\begin{equation}
    \Delta\mathrm{CI}^{(k)}
    =\delta^{2p}\sum_z
      \left[
          2\operatorname{Re}(c_z^*\Delta c_z)
          +|\Delta c_z|^2
      \right].
    \label{eq:incremental_CI}
\end{equation}
Both updates involve only determinants whose amplitudes change. The acceptance rule uses the corresponding change in $\sqrt{J_{p,\sigma}}$ or $\sqrt{\mathrm{CI}^{(k)}_{p,\sigma}}$.

The CI space and its eigendecomposition depend only on the Hamiltonian and determinant-selection settings, while the time kernels also depend on $T$. They can therefore be reused throughout the search. Each changed Pauli product acts on the $m_k+1$ source determinants to update the output amplitudes. Second-order moves generally cost more because the nested commutators couple more terms.

\section{Experimental Setup}
\label{sec:setup}

\subsection{Hamiltonians and Evolution Settings}
\label{sec:setup_ham}

We generate molecular Hamiltonians with the Quantum Hamiltonian Analysis Toolkit (QHAT)~\cite{krueger2026qhat,qhatsoftware} for nine diatomic molecules: H--H, He--H, He--He, Li--H, Li--Li, Be--H, Be--Be, B--H, and B--B. All use the hgbs-5 basis~\cite{lehtola2020hgbs} and the Jordan--Wigner mapping. Bond lengths are evenly spaced over $[0.6,3.0]\,L_{\mathrm{eq}}$, where QHAT defines $L_{\mathrm{eq}}$ as the sum of the two atoms' covalent radii~\cite{pyykko2009radii}. For each geometry, we construct active spaces of 4--20 spin orbitals (qubits) from the Hartree--Fock orbitals, with the remaining orbital occupations fixed. We use ten bond lengths per molecule at each of the seven active-space sizes from 4 to 16 qubits, giving up to $10\times7=70$ Hamiltonians per molecule. At 18 and 20 qubits, we use three bond lengths per molecule, giving $3\times2=6$ additional Hamiltonians per molecule. The number of nonidentity Pauli terms ranges from $K=14$ at 4 qubits to $K=14{,}250$ at 20 qubits. Each Hamiltonian is normalized as in Eq.~\eqref{eq:normalization}, and all orderings are evaluated from the same HF initial state.

We study first- and second-order Trotter evolution with step sizes $\delta\in\{1,0.5\}$ and evaluation times $T\in\{5,10,15,20,30,100\}$. The reference state $e^{-iHT}\ket{\mathrm{HF}}$ is computed using SciPy's \texttt{expm\_multiply} through 16 qubits~\cite{almohy2011expm} and matrix-free Lanczos time stepping at 18 and 20 qubits~\cite{park1986lanczos}. The Trotterized state is computed by state-vector simulation of the product formula. At 18 and 20 qubits, we use CUDA-Q~0.15.1~\cite{kim2023cudaq} for Trotterized evolution and CuPy for the reference, both in double precision on NVIDIA GPUs, mostly A100 (40~GB).

\begin{figure*}[t!]
    \centering
    \includegraphics[width=\textwidth]{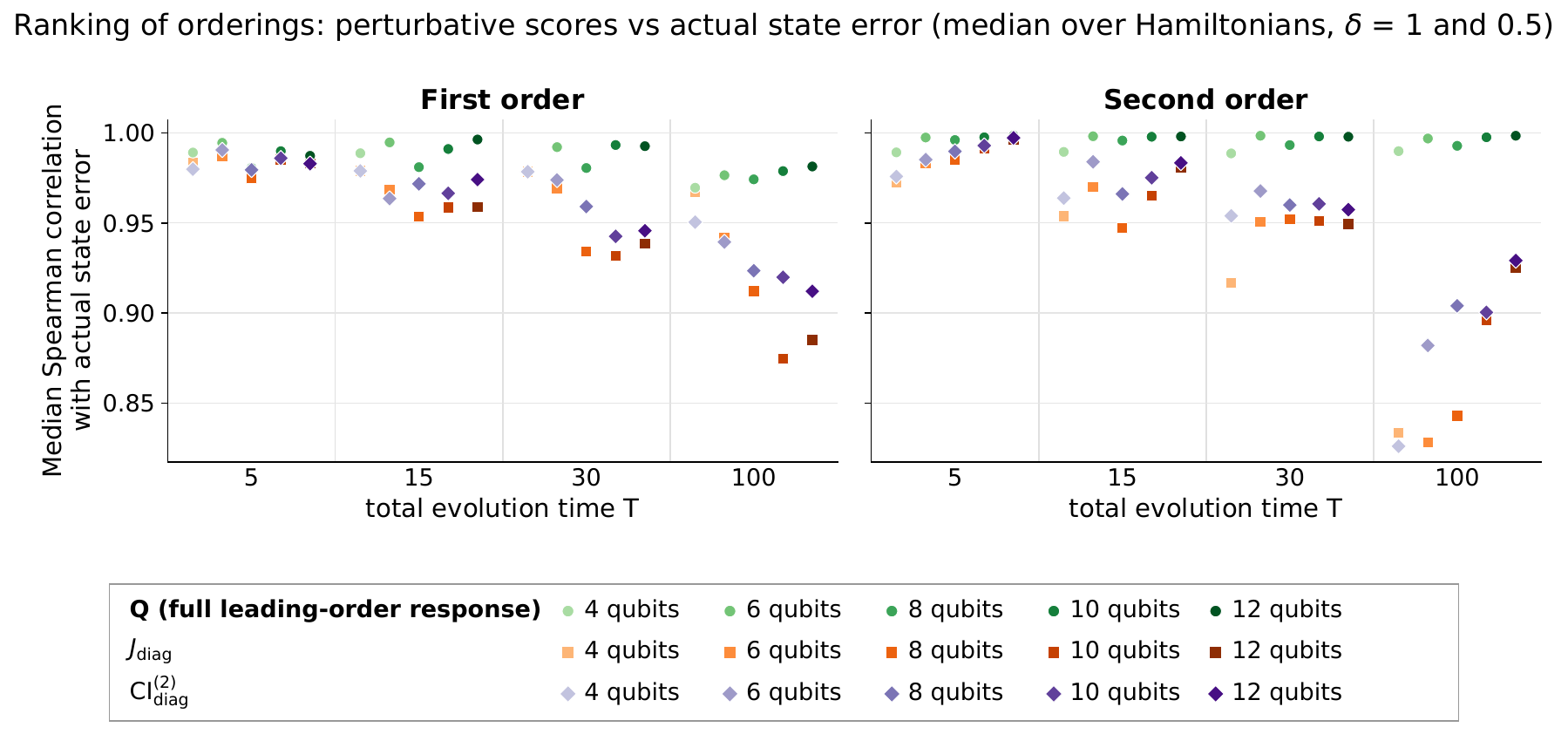}
    \caption{Median Spearman correlation between perturbative scores and actual Trotter state error versus evolution time $T=5,15,30,100$, for first-order (left) and second-order (right) Trotter evolution at 4--12 qubits. Each score has its own color and marker: the leading-order response reference (green circles; direct $Q$ at first order and the small-step estimate $\widehat Q$ at second order), $\Jdiag$ (orange squares), and $\CItwo$ (purple diamonds). Within each time region, points are spread by qubit count, with lighter to darker shades indicating 4 to 12 qubits. For each Hamiltonian and $T$, all scores rank the same 35 candidate orderings described in Section~\ref{sec:setup_eval}; each point is the median over 27 Hamiltonians and both step sizes, $\delta=1$ and $0.5$. All scores rank well at short times. $Q$ and $\widehat Q$ remain strongly correlated with actual error at longer times, while $\CItwo$ generally improves on $\Jdiag$.}
    \label{fig:score_ranking}
\end{figure*}

\subsection{Reference Orderings and Searches}
\label{sec:setup_search}

For each Hamiltonian, we evaluate four coefficient-based sorting rules and a fixed set of random orderings: ten through 16 qubits and three at 18 and 20 qubits. The sort with the smallest actual state error for each Trotter order, step size, and evolution time serves as the sorting baseline. Each ordering is repeated at every Trotter step.

All three searches use Eq.~\eqref{eq:SA_acceptance}, with the temperature decreasing geometrically from $\theta=0.05$ to $10^{-4}$ over $cK$ proposals. Error-SA and first-order score-based SA propose a random swap, an adjacent swap, or a reinsertion at a random position with probabilities 0.4, 0.3, and 0.3, respectively. Second-order score-based SA uses mostly local moves: adjacent swaps and reinsertions within 20 positions, with probability 0.05 of a reinsertion anywhere. Each search is run once with a fixed random seed.

Because Error-SA requires a Trotter simulation for each proposal, we run it only through 12 qubits, with budgets $c\in\{3,10,30,100\}$ and a separate fixed budget of 1000 total proposals. Through 10 qubits, it covers $T\in\{5,15,30\}$ and both step sizes; at 12 qubits, only $T=5$ and $\delta=1$. $\Jdiag$ SA runs at all four per-term budgets from 4 to 20 qubits at $T=5$. For comparisons across time, $\Jdiag$ SA and $\CItwo$ SA run separately at each evaluation time with $c=100$, restricted to $T\in\{5,15,30,100\}$ for second order at 20 qubits. Computational cost limits coverage: He--H is excluded from second-order $\CItwo$ SA at 18 qubits and from all second-order score-based searches at 20 qubits. Since $\delta$ enters the score objectives only through the common factor $\delta^p$, which cancels in the normalized acceptance rule, one score-based search serves both step sizes. Each returned score-based ordering is evaluated at both step sizes, whereas Error-SA runs separately for each step size.

\subsection{Evaluation Metrics and Computation}
\label{sec:setup_eval}

To assess how well each score ranks orderings, we compute its Spearman correlation with actual state error over 35 candidates per Hamiltonian and time: four coefficient sorts, six random orderings, 12 local perturbations of the sort with the lowest $\Jdiag$ score, one $\Jdiag$ SA ordering obtained with $c=30$, and 12 local perturbations of that ordering. Each perturbation consists of 3--39 random adjacent swaps. Unlike the sorting baseline in Section~\ref{sec:setup_search}, the sort used here is selected by $\Jdiag$, not actual state error. We evaluate the full-response reference for 4--12 qubits. At first order, we use the block-matrix exponential action~\cite{vanloan1978integrals}
\begin{equation}
    \exp\!\left[
        T\begin{pmatrix}
            -iH&-iD_{p,\sigma}\\
            0&-iH
        \end{pmatrix}
    \right]
    \begin{pmatrix}
        0\\
        \ket{\mathrm{HF}}
    \end{pmatrix},
\end{equation}
whose upper block is $-i\ket{q_{p,\sigma}(T)}$. The eigenbasis expression in Eq.~\eqref{eq:Q_eigenbasis} provides a check on small systems. At second order, we approximate $Q$ using
\begin{equation}
    \widehat Q_{2,\sigma}(T,\delta)
    =\left(\frac{\delta}{\delta_Q}\right)^2
      \epsilon_{2,\sigma}(T,\delta_Q),
    \qquad\delta_Q=1/8.
\end{equation}
This small-step estimate retains higher-order Trotter contributions that are absent from the leading-order response.

All searches run on single CPU cores of Intel Xeon Gold~6248 and Xeon E5-2660 nodes, with independent searches in parallel. We report wall-clock time per Hamiltonian and target evolution time. Error-SA timings include setup and annealing. Score-based timings exclude Hamiltonian loading, reusable commutator preprocessing, and, at second order, CI-space and initial-amplitude preprocessing. Final state-error evaluation is excluded from score-based search times. Beyond 12 qubits, Error-SA times are estimated from a per-step cost model fitted to 17{,}015 measured runs.

\begin{figure*}[t!]
    \centering
    \includegraphics[width=0.99\textwidth]{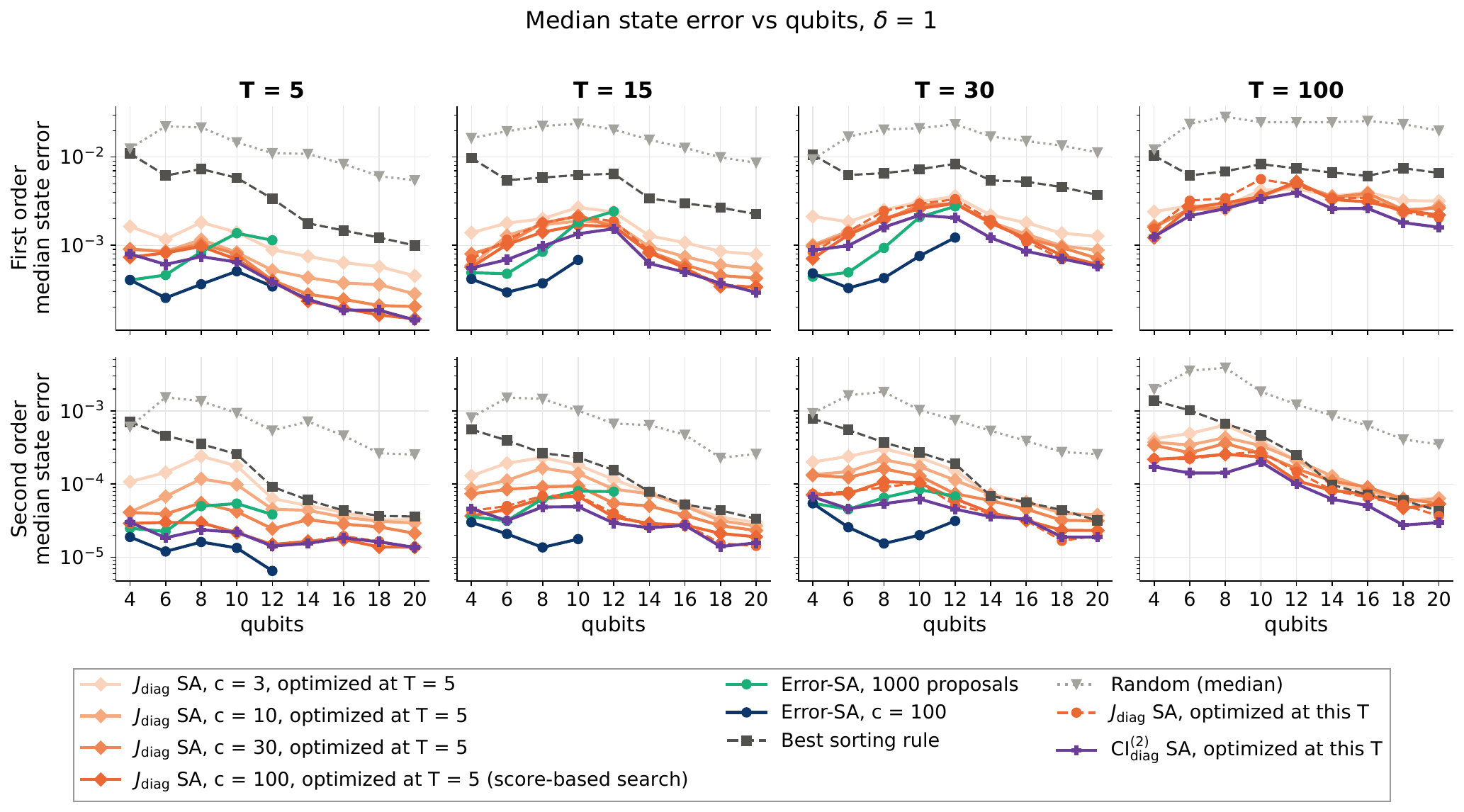}
    \caption{Median actual state error over molecular Hamiltonians and sampled bond lengths at $\delta=1$. Columns show $T=5,15,30,100$; rows show first- and second-order Trotter evolution. Curves compare sorting, random orderings, Error-SA, and score-based searches. The solid orange curves reuse $\Jdiag$ SA orderings optimized at $T=5$. The dashed orange curve ($\Jdiag$ SA) and the solid purple curve ($\CItwo$ SA) use orderings optimized separately at each target time, on the same Hamiltonians. Error-SA appears only at the times for which it was optimized. Search budgets are indicated in the legend.}
    \label{fig:CI2diag_error}
\end{figure*}

\section{Results}
\label{sec:results}

\subsection{Ordering Sensitivity and Direct-Error Optimization}
\label{sec:res_sorting}

Figure~\ref{fig:sorts_random} compares the four coefficient sorts with random orderings at $T=5$ and $\delta=1$. Coefficient sorting generally gives lower median errors than random ordering, especially in larger active spaces, but the best rule depends on the molecule, active-space size, and Trotter order. At first order, magnitude sorting gives lower median errors than signed sorting for Li--Li at 14--18 qubits, while the opposite holds for H--H at 18 qubits. At second order, Li--Li and Be--Be also show substantial differences between sorting rules. In some small active spaces, the random-ordering median is below all four sorting curves. 

The Error-SA curves in Fig.~\ref{fig:J_SA_error} show substantial improvements over the best coefficient sort at $T=5$ and $\delta=1$, with larger search budgets generally giving lower errors. Across instances through 12 qubits, the median per-instance error reduction increases from about $5\times$ at $c=3$ to $16\times$ at $c=100$ at first order, and from about $4\times$ to $19\times$ at second order. A fixed budget of 1000 proposals gives reductions of about $8.2\times$ and $7.5\times$, respectively, and provides fewer proposals per term as Hamiltonian size increases. These results support scaling the search budget with the number of terms and provide a reference for assessing score-based optimization.

\subsection{Predictive Accuracy of the Perturbative Scores}
\label{sec:res_ranking}

Figure~\ref{fig:score_ranking} shows the median Spearman correlation between each perturbative score and actual state error across evolution times and active-space sizes. At $T=5$, $\Jdiag$ and $\CItwo$ rank orderings well, with median correlations above 0.97, close to those of the full-response references. Across the tested times, the minimum median correlations are approximately 0.97 for the first-order response $Q$ and 0.99 for the second-order small-step reference $\widehat Q$. The correlations of $\Jdiag$ and $\CItwo$ decrease at longer times, but including source-state evolution generally improves ranking accuracy relative to $\Jdiag$ alone.

At $T=100$, the median $\Jdiag$ correlation drops to 0.87 at 10 qubits for first order and 0.83 at 6 qubits for second order. Including source-state evolution with $\CItwo$ improves these values to 0.92 and 0.88, respectively. Additional tests with five selected determinants (not shown) give modest ranking gains, suggesting that larger source spaces may further improve ranking accuracy. The normalization in Eq.~\eqref{eq:normalization} may partly explain the differences across sizes, since the same $T$ represents different physical evolution times for different Hamiltonians.

\begin{figure*}[t!]
    \centering
    \includegraphics[width=\textwidth]{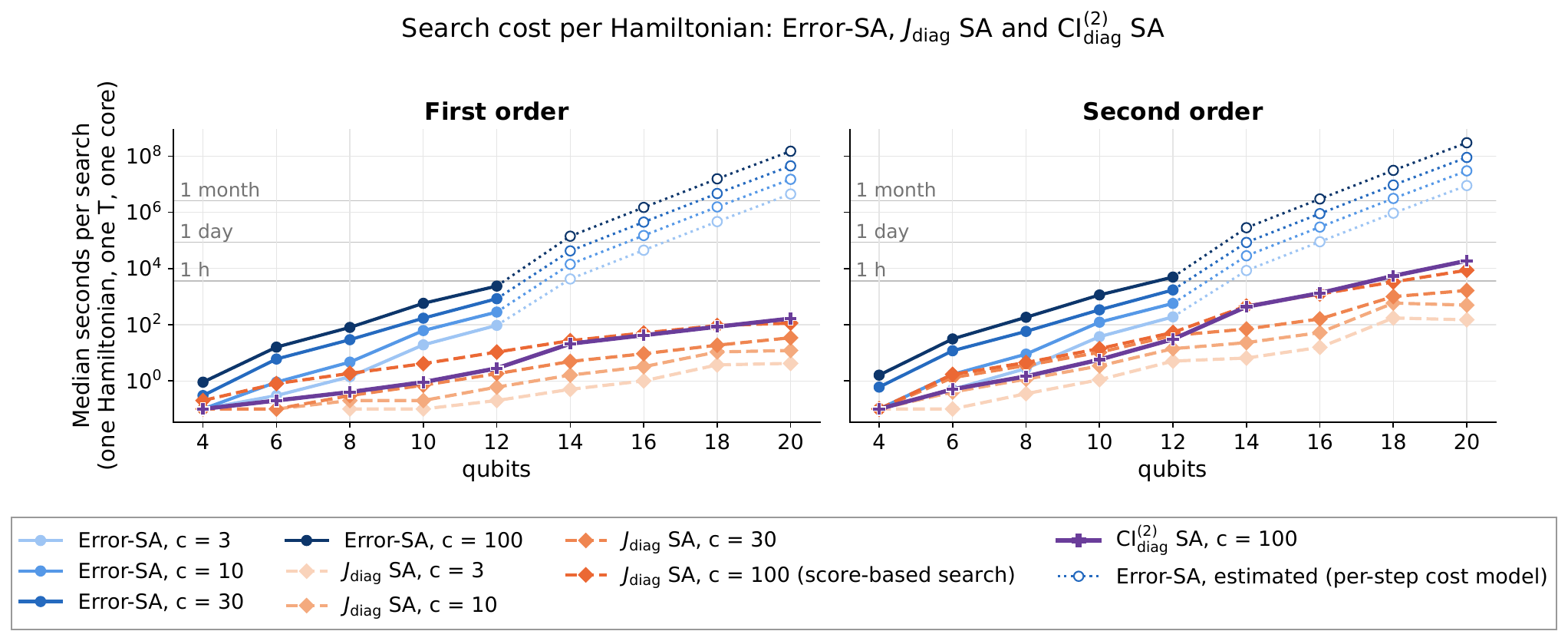}
    \caption{Median search time per Hamiltonian and target evolution time on one CPU core for Error-SA, $\Jdiag$ SA, and $\CItwo$ SA under first- and second-order Trotter evolution. Error-SA and $\Jdiag$ SA use budgets $c\in\{3,10,30,100\}$; $\CItwo$ SA uses $c=100$. Error-SA times are at $T=5$ and $\delta=1$; solid blue curves are measured, and dotted blue curves with open markers are cost-model estimates beyond 12 qubits. Orange and purple curves show score-based search times aggregated over target times. Timing scopes are described in Section~\ref{sec:setup_eval}. Horizontal lines mark one hour, one day, and one month. The score-based searches use different implementations and partly different machines, so their relative times are indicative only.}
    \label{fig:search_cost_J}
\end{figure*}

\subsection{State Error Achieved by Score-Based Optimization}
\label{sec:res_error}

At $T=5$, $\delta=1$, and $c=100$, $\Jdiag$ SA improves on the best coefficient sort for 99\% of Hamiltonians at first order and 98\% at second order (Fig.~\ref{fig:J_SA_error}). At first order, the median per-instance error reduction is about $8\times$, with medians between $5\times$ and $11\times$ across sizes through 20 qubits. At second order, the median reduction reaches $16\times$ at 4 qubits but falls to about $2.1\times$ at 18 qubits and $1.6\times$ at 20 qubits. Increasing $c$ from 3 to 100 lowers the median error at every size, by $1.4$--$3.5\times$ at first order and $2.3$--$8.1\times$ at second order. Larger budgets may improve these results further, although this remains untested beyond $c=100$. Through 12 qubits, Error-SA at the same budget finds lower errors for about 90\% and 87\% of Hamiltonians, respectively, with median per-instance advantages of about twofold. Score-based search gives up some accuracy but extends optimization to 20 qubits at substantially lower cost (Section~\ref{sec:res_cost}).

Figure~\ref{fig:CI2diag_error} compares the median state errors achieved by $\CItwo$ SA and $\Jdiag$ SA across evolution times at $\delta=1$. The two methods give broadly similar median errors at $T=5$. At $T=100$, where $\Jdiag$ ranks orderings less reliably, $\CItwo$ SA reduces the median error by $1.2$--$1.7\times$ at first order and $1.2$--$1.9\times$ at second order relative to $\Jdiag$ SA across all sizes from 4 to 20 qubits. These results show that using up to two additional determinants improves the optimized orderings at longer times, suggesting that larger CI spaces may offer further gains. Both searches use $c=100$ and are optimized at the evaluation time.

\subsection{Transfer Across Evolution Times}
\label{sec:res_transfer}

The solid orange curves in Fig.~\ref{fig:CI2diag_error} show the errors of $\Jdiag$ SA orderings optimized at $T=5$ and reused at longer times, with $\delta=1$ throughout. At first order and $c=100$, their median errors remain below the best-sort baseline at all tested times, reaching $0.12$--$0.71$ times the baseline at $T=100$. Through 10 qubits, these orderings also outperform $\Jdiag$ SA optimized directly at $T=100$, while the two give similar median errors at larger sizes. This is consistent with the reduced ranking accuracy of $\Jdiag$ at longer times. Optimizing its score at the target time does not necessarily produce a more accurate ordering. At second order, the transferred orderings exceed the sorting baseline at 16 and 20 qubits at $T=100$. In contrast, $\CItwo$ SA optimized at $T=100$ gives lower median errors than the transferred orderings across all tested sizes, showing the benefit of including source-state evolution for long-time optimization.

\subsection{Search Cost and Scaling}
\label{sec:res_cost}

Figure~\ref{fig:search_cost_J} compares search times, with cost-model estimates for Error-SA beyond 12 qubits. Error-SA times are at $T=5$ and $\delta=1$, while score-based times are medians over target evolution times. Each Error-SA proposal requires a Trotter simulation whose cost grows with state dimension and step count. Score-based searches update affected amplitudes at a cost independent of step count. Their measured runtimes grow more slowly, although second-order updates cost more because they involve nested commutators. At 20 qubits and $c=100$, first-order $\Jdiag$ SA takes a median of 114~s per Hamiltonian and target time, compared with an estimated $1.5\times10^8$~s for Error-SA. At the same size and budget, second-order $\Jdiag$ SA and $\CItwo$ SA achieve estimated speedups of about $3.4\times10^4$ and $1.6\times10^4$, respectively, over Error-SA. These comparisons use the timing scopes in Section~\ref{sec:setup_eval}. Differences in implementations and hardware limit direct comparisons between the score-based methods.

To assess the cost of larger CI source spaces, we estimate first-order search times at $T=100$ and $c=100$ from sampled proposal timings. For score-based SA, we multiply the average time per sampled proposal by $cK$. For Error-SA, we multiply the time for one Trotter simulation by $cK$. The estimated Error-SA cost is $1.8\times10^3$--$1.4\times10^6$ times the $\Jdiag$ SA cost over 8--16 qubits. Across 8--18 qubits, CI spaces with two, five, and ten selected determinants cost about $1.0$--$1.5$, $1.1$--$2.1$, and $1.1$--$3.0$ times as much as $\Jdiag$ SA, respectively, indicating modest additional search cost for larger source spaces.

\section{Conclusion}
\label{sec:conclusion}

We developed perturbative objective scores that replace candidate state-vector simulations with incremental updates during Trotter term-ordering search. Across nine diatomic molecules with 4--20 qubits, $\Jdiag$ SA achieves a median per-instance error reduction of about $8\times$ relative to the best coefficient sort at first order, with second-order medians ranging from $1.6\times$ to $16\times$ across sizes at $T=5$ and $\delta=1$. At 20 qubits, first-order search takes about two minutes per Hamiltonian and target time, roughly $10^6$ times faster than the estimated Error-SA cost at the same proposal budget under the reported timing scopes. Including source-state evolution improves ordering selection at longer times. At $T=100$ and $\delta=1$, $\CItwo$ SA, using HF plus up to two selected determinants, reduces median error by $1.2$--$1.7\times$ at first order and $1.2$--$1.9\times$ at second order relative to $\Jdiag$ SA.

When electron correlation in a molecule involves more orbitals, a larger CI source space may be needed to capture the initial state's evolution. Enlarging this space may improve ordering selection, but retains diagonal propagation after the correction and does not guarantee better orderings. Future work can explore larger source spaces, improved output propagation, and other initial states, and test whether the error reductions allow fewer Trotter steps or a lower order at a target accuracy.

\section*{Acknowledgment}
The research presented in this article was supported by the NNSA's Advanced Simulation and Computing Beyond Moore's Law program at Los Alamos National Laboratory and the Laboratory Directed Research and Development program of Los Alamos National Laboratory under project number 20260043DR. This work has been assigned LANL technical report number LA-UR-26-31032.

\bibliographystyle{plainurl}
\bibliography{main}

\end{document}